\documentclass[11pt,a4paper]{article}

\usepackage[T1]{fontenc}
\usepackage[utf8]{inputenc}
\usepackage{amsmath,amssymb,amsthm}
\usepackage[margin=2.8cm]{geometry}
\usepackage{enumitem}
\usepackage{booktabs}
\usepackage[dvipsnames]{xcolor}
\usepackage[hidelinks]{hyperref}

\hypersetup{
  colorlinks   = true,
  urlcolor     = blue,
  linkcolor    = Purple,
  citecolor   = red
}

\usepackage{authblk}

\theoremstyle{definition}
\newtheorem{theorem}{Theorem}[section]
\newtheorem{proposition}[theorem]{Proposition}
\newtheorem{lemma}[theorem]{Lemma}
\newtheorem{corollary}[theorem]{Corollary}

\newtheorem{definition}[theorem]{Definition}
\newtheorem{remark}[theorem]{Remark}

\newcommand{\F}{\mathbb{F}}
\newcommand{\C}{\mathcal{C}}
\newcommand{\PG}{\mathrm{PG}}
\newcommand{\AG}{\mathrm{AG}}
\newcommand{\RS}{\mathrm{RS}}
\newcommand{\MDS}{\mathrm{MDS}}
\newcommand{\Tr}{\mathrm{Tr}}
\newcommand{\N}{\mathrm{N}}
\newcommand{\cL}{\mathcal{L}}
\newcommand{\cR}{\mathcal{R}}

\title{Explicit higher order MDS codes of dimension three\\ in every characteristic}
\author[1]{Edwin Feneux}
\author[2]{Alessandro Neri}
\author[2]{Paolo Santonastaso}
 \affil[1]{Télécom Paris, France}
 \affil[2]{University of Naples Federico II, Italy}
\date{}

\begin{document}

\maketitle

\begin{abstract}
An $[n,3]$ code is $\MDS(3)$ if the columns of a generator matrix form an arc of the projective plane such that no three secant lines with pairwise disjoint pairs of endpoints are concurrent. This is the strongest of the higher order MDS conditions in dimension three; these codes and their duals arise from maximally recoverable tensor codes and from optimally list-decodable codes. Explicit Reed--Solomon codes with this property over fields of size $O(n^3)$ were known in characteristic at least five. We show that, for every prime power $q$, suitable points of a hyperbola or of an ellipse of the affine plane $\F_q+\theta\F_q\subseteq\F_{q^3}$ are the evaluation points of an $\MDS(3)$ Reed--Solomon code of dimension three, of length $(q\pm1)/2$ for $q$ odd and $(q\pm1)/3$ for $q$ even. These codes remain $\MDS(3)$ when the point at infinity is added to the evaluation points. This gives explicit $\MDS(3)$ Reed--Solomon codes of dimension three and length $n$ over fields of size $O(n^3)$ in every characteristic, and of size $(8+o(1))n^3$ when the characteristic is not prescribed. We also show that the known construction, which is based on a parabola, extends to characteristic three. In the other direction, we prove that an $\MDS(3)$ Reed--Solomon code of dimension three and length $n$ over $\F_q$ exists only if $q\ge n^2-7n+11$, which is asymptotically twice the bound known for arbitrary codes, and that a set of evaluation points contained in a two-dimensional $\F_q$-subspace has at most $2q$ elements, and fewer than $\sqrt3\,q+2$ if $q$ is odd.
\end{abstract}



\section{Introduction}

Higher order MDS codes were introduced by Brakensiek, Gopi and Makam \cite{BGM22} in connection with maximally recoverable tensor codes \cite{GHKSWY17}, and independently by Roth \cite{Rot22} in connection with list decoding. Let $\F$ be a field and let $1\le k\le n$ be integers.
An $[n,k]$ code over $\F$ is a $k$-dimensional $\F$-subspace
$\C$ of $\F^n$. Let $\C$ be an $[n,k]$ code with generator matrix $G$. For a set $A\subseteq[n]$, denote by $G_A$ the span of the columns of $G$ indexed by $A$. For $L\ge2$, the code $\C$ is $\MDS(L)$ if
\[
\dim\bigl(G_{A_1}\cap\dots\cap G_{A_L}\bigr)=\dim\bigl(W_{A_1}\cap\dots\cap W_{A_L}\bigr)\qquad\text{for all }A_1,\dots,A_L\subseteq[n],
\]
where $W$ is a $k\times n$ matrix whose entries are independent indeterminates. The $\MDS(2)$ codes are the MDS codes, $\MDS(L)$ implies $\MDS(L-1)$, and $\MDS(L)$ is equivalent to $\MDS(k)$ for every $L\ge k$ \cite{BGM22,BGM23}. A code $\C$ is $\MDS(L)$ if and only if the tensor product of $\C$ with the $[L,L-1]$ parity check code is a maximally recoverable tensor code \cite{BGM22}, and $\C$ is $\MDS(L+1)$ if and only if its dual attains the generalized Singleton bound for list decoding with lists of size up to $L$ \cite{Rot22,BGM23}.

Generic codes are $\MDS(L)$ for every $L$, and the problem is to determine the smallest fields over which $[n,k]$ $\MDS(L)$ codes exist, and to construct such codes explicitly. In this paper we consider codes of dimension three. Here the only condition beyond the MDS property is $\MDS(3)$; moreover, the dual of an $\MDS(3)$ code is $\MDS(3)$ \cite{Rot22,BGM22}, so that the results apply to codes of codimension three as well.

An $[n,k]$ $\MDS(3)$ code over $\F_q$ requires $q\ge\binom{n-2}{k-1}-1$ \cite[Theorem~6]{BDG24}; when $k=3$, this bound can be sharpened to $q\ge\binom{n-2}{2}+1$,
as shown in Proposition~\ref{prop:lower}. In the other direction, $[n,3]$ $\MDS(3)$ codes exist over fields of size $O(n^5)$ \cite{Rot22} and $O(n^5/\log n)$ \cite[Theorem~5.8]{KMG21}, the latter being stated in terms of maximally recoverable codes, and the first explicit construction required a field of size $O(n^{32})$ \cite{Rot22}. Brakensiek, Dhar and Gopi \cite{BDG24} considered the Reed--Solomon codes with evaluation points
\[
y+\theta y^2,\qquad y\in S\subseteq\F_q,
\]
where $\theta$ is an element of an extension of $\F_q$. They proved that this code is $\MDS(3)$ when $q$ is odd, $S=\F_q$ and $\theta$ has degree $4$ over $\F_q$, which gives field size $n^4$ \cite[Theorem~36]{BDG24}, and when $q$ is a power of $7$, $\theta^3=2$ and $S$ is a suitable set of $q/7$ elements, which gives field size $O(n^3)$ \cite[Theorems~13 and~39]{BDG24}; a variant with field size $O(n^4)$ in characteristic $2$ is given in \cite[Remark~38]{BDG24}. The construction over $\F_{q^3}$ was extended to every characteristic $p\ge5$ in \cite{Fen26}, with $|S|=q/5$ for $p=5$ and $|S|=\lfloor(p-1)/6\rfloor\,q/p$ for $p\ge7$. Whether $[n,3]$ $\MDS(3)$ codes exist over fields of size $O(n^2)$ is an open question \cite[Question~18]{BDG24}.

For codes of arbitrary dimension $k$ the known explicit constructions require much larger fields. There are explicit $[n,k]$ $\MDS(3)$ Reed--Solomon codes over fields of size $n^{k^{O(k)}}$ \cite[Theorem~12]{BDG24}, and Chatterjee, Ghosh, Guo, Gurjar, Raj and Zhang \cite[Theorem~1.3]{CGGGRZ26} recently gave a deterministic construction of $[n,k]$ $\MDS(3)$ Reed--Solomon codes over fields of size $(nk)^{Q}$, where $Q$ is quasi-polynomial in $nk$. The second bound is much smaller than the first when $k$ is proportional to $n$, but it is not polynomial in $n$ when $k$ is fixed; in particular, for $k=3$ it does not improve on the field sizes mentioned above.

Our main result is the following. We denote by $\RS_3(X)$ the Reed--Solomon code of dimension three with evaluation set $X$, and by $\RS_3(X\cup\{\infty\})$ the code obtained by adding the column $(0,0,1)^{\top}$ to its generator matrix; see Section~\ref{sec:prelim}.

\begin{theorem}\label{thm:main}
Let $q\ge5$ be a prime power and put
\[
n_q=\begin{cases}(q-1)/2&\text{if }q\equiv3\pmod 4,\\ (q+1)/2&\text{if }q\equiv1\pmod4,\\ (q-1)/3&\text{if $q$ is even and }q\equiv1\pmod3,\\ (q+1)/3&\text{if $q$ is even and }q\equiv2\pmod3.\end{cases}
\]
There is an explicit set $X\subseteq\F_{q^3}$ with $|X|=n_q$ such that $\RS_3(X\cup\{\infty\})$ is an $\MDS(3)$ code of length $n_q+1$. In particular $\RS_3(X)$ is $\MDS(3)$.
\end{theorem}

Since subsets of the evaluation sets again give $\MDS(3)$ codes, Theorem~\ref{thm:main} gives codes of every length in each characteristic.

\begin{corollary}\label{cor:main}
Let $p$ be a prime, let $n\ge3$ be an integer and let $q$ be the smallest power of $p$ such that $q\ge2n-1$ if $p$ is odd, and $q\ge3n-2$ if $p=2$. Then there is an explicit $[n,3]$ $\MDS(3)$ Reed--Solomon code over $\F_{q^3}$. In particular,
\[
q^3<
\begin{cases}
p^3(2n-1)^3 & \text{if $p$ is odd},\\
8(3n-2)^3   & \text{if $p=2$}.
\end{cases}
\]
\end{corollary}

In characteristics $2$ and $3$ the explicit constructions of Reed--Solomon codes known so far required fields of size $O(n^4)$. In characteristic $p\ge5$ the constructions of \cite{BDG24,Fen26} have length at most $q/5$ over $\F_{q^3}$, hence field size at least $125n^3$, while Theorem~\ref{thm:main}, applied with a prime $q=(2+o(1))n$, gives field size $(8+o(1))n^3$.

The sets $X$ of Theorem~\ref{thm:main} are of the following form. If $q\equiv3\pmod 4$, then $X$ consists of the elements $y+\theta y^{-1}$, where $y$ ranges over the nonzero squares of $\F_q$ and $\theta$ is a non-square of $\F_{q^3}$ not in $\F_q$; if $q$ is a power of $4$, squares are replaced by cubes. In the remaining cases $X$ consists of elements $(y+\theta)/M(y)$, where $M$ is an irreducible quadratic polynomial over $\F_q$ and $y$ ranges over a subset of $\F_q$ corresponding to a coset of the subgroup of index $2$ or $3$ of the group of $(q+1)$-th roots of unity of $\F_{q^2}$. In the affine plane $\F_q+\theta\F_q$ the points $y+\theta y^2$ of \cite{BDG24} lie on a parabola, whereas the sets above lie on a hyperbola and on an ellipse. The points of an affine conic are parametrized by a group, namely $(\F_q,+)$, $\F_q^*$ and the group of $(q+1)$-th roots of unity, respectively. For the parabola, the condition on $S$ in \cite{BDG24,Fen26} is that no six distinct elements of $S$ have sum zero, and sets with this property of size proportional to $q$ require $p\ge5$. For the hyperbola and the ellipse the sum is replaced by a product, and a coset of a subgroup of small index has the required property.

We also revisit the parabola. We show that the condition $\theta^3=2$ of \cite{BDG24}, or more generally the condition of \cite{Fen26} that the minimal polynomial of $\theta$ has no linear term, can be dropped if the sum zero is replaced by $-\Tr(\theta^{-1})$, where $\Tr$ is the trace of $\F_{q^3}/\F_q$ (Theorem~\ref{thm:parabola}). As a consequence, the points $y+\theta y^2$ give $\MDS(3)$ codes of length $q/3$ over $\F_{q^3}$ in characteristic $3$ (Corollary~\ref{cor:parabola}). In all these constructions the point at infinity can be added to the evaluation points (Proposition~\ref{prop:infinity}).

Finally, we prove some bounds for Reed--Solomon codes. If $X\subseteq\F_q\cup\{\infty\}$ and $\RS_3(X)$ is $\MDS(3)$, then $q\ge|X|^2-7|X|+11$ (Theorem~\ref{thm:conic}). For $|X|\ge8$ this improves the bound of Proposition~\ref{prop:lower}, asymptotically by a factor two, and it shows that an $\MDS(3)$ Reed--Solomon code of dimension three and length $n$ requires a field with at least $(1-o(1))n^2$ elements. If $\RS_3(X)$ is $\MDS(3)$ and $X$ is contained in a two-dimensional $\F_q$-subspace of an extension of $\F_q$, then $|X|\le2q$, and $|X|<\sqrt3\,q+2$ if $q$ is odd (Proposition~\ref{prop:plane}). Moreover, for $q$ odd a subset of the hyperbola or of the ellipse with this property has at most $(q+3)/2$, respectively $(q+5)/2$, elements (Proposition~\ref{prop:centre}). Thus, for $q$ odd, the sets of Theorem~\ref{thm:main} have the largest possible size among the subsets of these two conics up to two elements, and among all subsets of $\F_q+\theta\F_q$ up to a factor $2\sqrt3$; for $q$ even the factor is $6$.

The arcs associated with $[n,3]$ $\MDS(3)$ codes (see Lemma~\ref{lem:arc}) have recently been considered by Nagy and Weiner \cite{NW26}, under the name of point sets in general position on level two. They denote by $\mathrm{gen}_2(q)$ the largest size of such a set in $\PG(2,q)$ and prove that $\mathrm{gen}_2(q)=O(q^{1/2})$ and $\mathrm{gen}_2(q)=\Omega\bigl((q\log q)^{1/5}\bigr)$ \cite[Theorem~6.3]{NW26}; in terms of codes, these correspond to the bounds $\Omega(n^2)$ and $O(n^5/\log n)$ on the field size quoted above. A set $A\subseteq\F_q$ such that the points $(1:u:u^2)$, $u\in A$, are in general position on level two is called a projective $2$-Sidon set in \cite{NW26}, and the largest size of such a set is asked for in \cite[Problem~6.4]{NW26}. By Lemma~\ref{lem:RS}, these are the sets $A$ such that $\RS_3(A)$ is $\MDS(3)$. Hence Theorem~\ref{thm:main} gives explicit projective $2$-Sidon sets with $n_q$ elements in $\F_{q^3}$, and Theorem~\ref{thm:conic} shows that a projective $2$-Sidon set in $\F_q$ has fewer than $\sqrt q+4$ elements.

The paper is organized as follows. Section~\ref{sec:prelim} contains the description of $\MDS(3)$ codes of dimension three in terms of arcs and the algebraic identities used later. The constructions are given in Section~\ref{sec:constructions}. Section~\ref{sec:remarks} contains the lower bound for Reed--Solomon codes and the bounds for subsets of a plane.

\section{Preliminaries}\label{sec:prelim}

Throughout the paper $\F$ denotes a field, $\F_q$ is the finite field with $q$ elements, and $\Tr$ and $\N$ denote the trace and the norm of $\F_{q^3}/\F_q$.

\subsection{Arcs}

We use the following facts.

\begin{proposition}[see \textnormal{\cite[Theorem 1.15]{BGM23} and \cite[Lemma 3.1]{BGM22}}]\label{prop:known}
Let $\C$ be an MDS $[n,k]$ code with generator matrix $G$, let $W$ be a $k\times n$ matrix of independent indeterminates and let $L\ge2$.
\begin{enumerate}[label=\textup{(\alph*)}]
\item If $A_1,\dots,A_L\subseteq[n]$ and $|A_i|\le k$ for all $i$, then
\[
\dim\bigl(W_{A_1}\cap\dots\cap W_{A_L}\bigr)=\max_{P_1\sqcup\dots\sqcup P_s=[L]}\Bigl(\sum_{j=1}^s\Bigl|\bigcap_{i\in P_j}A_i\Bigr|-(s-1)k\Bigr),
\]
where the maximum is over all partitions of $[L]$.
\item $\C$ is $\MDS(L)$ if and only if $G_{A_1}\cap\dots\cap G_{A_L}=0$ for all $A_1,\dots,A_L\subseteq[n]$ such that $|A_i|\le k$, $\sum_i|A_i|=(L-1)k$ and $W_{A_1}\cap\dots\cap W_{A_L}=0$.
\end{enumerate}
\end{proposition}

Let $\C$ be an MDS $[n,3]$ code. The columns of a generator matrix define $n$ points of the projective plane $\PG(2,\F)$, which form an \emph{arc} $K$, that is, no three of them are collinear. Multiplying the columns by nonzero scalars does not affect the $\MDS(L)$ property, so this is a property of $K$. A \emph{secant} of $K$ is a line joining two points of $K$.

 We now describe the geometric counterpart of the $\MDS(3)$ codes of dimension three; see also \cite[p.~7127]{BGM22}. We include the proof for completeness

\begin{lemma}[\cite{BGM22}]\label{lem:arc}
Let $\C$ be an MDS $[n,3]$ code with associated arc $K$. Then $\C$ is $\MDS(3)$ if and only if no three secants of $K$ with pairwise disjoint pairs of endpoints are concurrent; equivalently, no point of $\PG(2,\F)\setminus K$ lies on three secants of $K$.
\end{lemma}

\begin{proof}
Let $P_1,\dots,P_n$ be the points of $K$ and let $A_1,A_2,A_3$ be as in Proposition~\ref{prop:known}(b), with $k=L=3$. If one of the sets has three elements, say $|A_1|=3$, then $|A_2|+|A_3|=3$ and the partition $\{1\},\{2,3\}$ in Proposition~\ref{prop:known}(a) gives $A_2\cap A_3=\emptyset$; hence $G_{A_2}\cap G_{A_3}=0$, because the code is MDS. So we may assume that $|A_1|=|A_2|=|A_3|=2$. By Proposition~\ref{prop:known}(a), in this case $W_{A_1}\cap W_{A_2}\cap W_{A_3}=0$ if and only if the three pairs are distinct and have no common element, and $G_{A_1}\cap G_{A_2}\cap G_{A_3}=0$ means that the three secants defined by the pairs have no common point. If two of the pairs have a common element $c$, the corresponding secants meet only in $P_c$, which does not lie on the third secant. Hence only pairwise disjoint pairs give a condition. For the last assertion, note that two secants through a point not in $K$ have disjoint pairs of endpoints, and that three secants with pairwise disjoint pairs of endpoints cannot meet in a point of $K$.
\end{proof}

In \cite{NW26} the arcs with this property are called point sets in \emph{general position on level two}. The following bound is the case $k=3$ of \cite[Theorem~6]{BDG24}, with a slightly better constant.

\begin{proposition}\label{prop:lower}
If there is an $[n,3]$ $\MDS(3)$ code over $\F_q$, $n\ge4$, then $q\ge\binom{n-2}2+1$.
\end{proposition}

\begin{proof}
Let $\ell$ be the secant joining two points $P,P'$ of the associated arc $K$. Each of the $\binom{n-2}2$ secants of $K\setminus\{P,P'\}$ meets $\ell$ in a point different from $P$ and $P'$. Two of these secants with a common endpoint meet outside $\ell$, and two of them with disjoint pairs of endpoints do not meet on $\ell$ by Lemma~\ref{lem:arc}. Hence $\ell$ has at least $\binom{n-2}2+2$ points.
\end{proof}

\subsection{Reed--Solomon codes}

For a finite set $X\subseteq\F$ with $|X|\ge3$, the Reed--Solomon code $\RS_3(X)$ is the code generated by the matrix with columns $(1,x,x^2)^{\top}$, $x\in X$. Its arc consists of the points $P_x=(1:x:x^2)$ of a conic. For $u\ne v$ the line joining $P_u$ and $P_v$ has equation $uvX_0-(u+v)X_1+X_2=0$, as the polynomial $Z^2-(u+v)Z+uv$ vanishes at $u$ and $v$.

\begin{definition}\label{def:inv}
Three pairs $\{u_1,v_1\}$, $\{u_2,v_2\}$, $\{u_3,v_3\}$ of elements of $\F$ are \emph{in involution} if
\[
\det\begin{pmatrix}1&u_1+v_1&u_1v_1\\1&u_2+v_2&u_2v_2\\1&u_3+v_3&u_3v_3\end{pmatrix}=0 .
\]
\end{definition}

Equivalently, the polynomials $(Z-u_i)(Z-v_i)$, $i=1,2,3$, are linearly dependent; the pairs of roots of the polynomials of a pencil of quadratic polynomials are the pairs exchanged by an involution of the projective line, whence the name. Lemma~\ref{lem:arc} gives the following criterion.

\begin{lemma}[{\cite[Lemma~22]{BDG24}; see also \cite{BGM22,Rot22}}]\label{lem:RS}
Let $X\subseteq\F$ be a finite set with $|X|\ge3$. Then $\RS_3(X)$ is $\MDS(3)$ if and only if no three pairwise disjoint pairs of elements of $X$ are in involution.
\end{lemma}

In particular, whether $\RS_3(X)$ is $\MDS(3)$ does not depend on the field containing $X$. Moreover, for $c\in\F^*$ and $d\in\F$ the codes $\RS_3(X)$ and $\RS_3(cX+d)$ coincide, up to the order of the coordinates, since the substitution $Z\mapsto cZ+d$ preserves the space of polynomials of degree at most two. The subsets $X$ of $\F_q$ such that $\RS_3(X)$ is $\MDS(3)$ are the projective $2$-Sidon sets of \cite{NW26}.

We shall also consider the code $\RS_3(X\cup\{\infty\})$ obtained by adding the column $(0,0,1)^{\top}$ to the generator matrix of $\RS_3(X)$. The corresponding point $P_\infty=(0:0:1)$ lies on the conic $X_0X_2=X_1^2$, which contains the points $P_x$, and the line joining $P_u$ and $P_\infty$ has equation $uX_0-X_1=0$. Accordingly, we extend Definition~\ref{def:inv} to pairs of elements of $\F\cup\{\infty\}$ by associating the row $(0,1,u)$, that is, the polynomial $Z-u$, with the pair $\{u,\infty\}$. With this convention Lemma~\ref{lem:RS} holds for subsets $X$ of $\F\cup\{\infty\}$. The group $\mathrm{PGL}(2,\F)$ of the maps $x\mapsto(\alpha x+\beta)/(\gamma x+\delta)$ acts on $\F\cup\{\infty\}$, and it maps pairs in involution to pairs in involution, because it acts linearly on the binary quadratic forms $(Z-uW)(Z-vW)$ and $W(Z-uW)$ which correspond to the pairs $\{u,v\}$ and $\{u,\infty\}$. In particular, for $X\subseteq\F\cup\{\infty\}$ the $\MDS(3)$ property of $\RS_3(X)$ is invariant under this group.

The following result is a straightforward computation of a polynomial $3\times 3$ determinant, whose proof is omitted.
\begin{lemma}\label{lem:identity}
For indeterminates $a_1,a_2,a_3,b_1,b_2,b_3$,
\[
\det\begin{pmatrix}1&a_1+b_1&a_1b_1\\1&a_2+b_2&a_2b_2\\1&a_3+b_3&a_3b_3\end{pmatrix}
=(a_1-b_2)(a_2-b_3)(a_3-b_1)-(a_1-b_3)(a_2-b_1)(a_3-b_2).
\]
\end{lemma}

\section{Constructions}\label{sec:constructions}

In this section we construct $\MDS(3)$ Reed--Solomon codes of
dimension three over $\F_{q^3}$ by choosing evaluation points on
three types of affine conics. We first revisit the parabola
construction and extend it to characteristic three, where it gives
codes of length $q/3$ for $q\ge 9$. We then use a hyperbola or an
ellipse to obtain, for every prime power $q\ge 5$, codes of length
$(q\pm1)/2$ for odd $q$ and $(q\pm1)/3$ for even $q$, with the
sign determined by the congruence conditions in
Theorem~\ref{thm:main}. In each construction, we show that adding
the point at infinity preserves the $\MDS(3)$ property. Together,
these results give explicit $[n,3]$ $\MDS(3)$ codes over fields of
size $O(n^3)$ in every fixed characteristic.

\subsection{Lifts}

Let $S\subseteq\F_q$ and let $g\colon S\to\F_q$ be a map. For an indeterminate $T$ and $y\in S$ put $x_y=y+T\,g(y)$. For distinct $s,t\in S$ we have
\begin{equation}\label{eq:diff}
x_s-x_t=(s-t)\bigl(1+T\,g[s,t]\bigr),\qquad\text{where}\quad g[s,t]=\frac{g(s)-g(t)}{s-t}\in\F_q .
\end{equation}
Let $\{a_1,b_1\}$, $\{a_2,b_2\}$, $\{a_3,b_3\}$ be pairwise disjoint pairs of elements of $S$ and let
\[
\Delta=
\det\begin{pmatrix}
1 & x_{a_1}+x_{b_1} & x_{a_1}x_{b_1}\\
1 & x_{a_2}+x_{b_2} & x_{a_2}x_{b_2}\\
1 & x_{a_3}+x_{b_3} & x_{a_3}x_{b_3}
\end{pmatrix}
\in\F_q[T].
\]
Put $\cL=\{(a_1,b_2),(a_2,b_3),(a_3,b_1)\}$ and $\cR=\{(a_1,b_3),(a_2,b_1),(a_3,b_2)\}$. By Lemma~\ref{lem:identity} and \eqref{eq:diff},
\begin{equation}\label{eq:Delta}
\Delta=e\prod_{(s,t)\in\cL}\bigl(1+T\,g[s,t]\bigr)-o\prod_{(s,t)\in\cR}\bigl(1+T\,g[s,t]\bigr),
\end{equation}
where $e=\prod_{(s,t)\in\cL}(s-t)$ and $o=\prod_{(s,t)\in\cR}(s-t)$ are nonzero elements of $\F_q$. Hence $\Delta=\Delta_0+\Delta_1T+\Delta_2T^2+\Delta_3T^3$ has degree at most $3$, and
\begin{equation}\label{eq:coeff}
\Delta_0=e-o,\qquad \Delta_1=e\sum_{\cL}g[s,t]-o\sum_{\cR}g[s,t],\qquad \Delta_3=e\prod_{\cL}g[s,t]-o\prod_{\cR}g[s,t].
\end{equation}
Note that each of the six elements $a_i,b_i$ occurs in exactly one pair of $\cL$ and in exactly one pair of $\cR$, and that  \[
\Delta_0=
\det\begin{pmatrix}
1 & a_1+b_1 & a_1b_1\\
1 & a_2+b_2 & a_2b_2\\
1 & a_3+b_3 & a_3b_3
\end{pmatrix}.
\]

If $\theta$ is an element of an extension of $\F_q$ and $\theta\notin\F_q$, then by \eqref{eq:diff} the elements $y+\theta g(y)$, $y\in S$, are distinct, and by Lemma~\ref{lem:RS} the code $\RS_3(\{y+\theta g(y):y\in S\})$ is $\MDS(3)$ if and only if $\Delta(\theta)\ne0$ for every choice of three pairwise disjoint pairs of elements of $S$.

\begin{lemma}\label{lem:zero}
Assume that $g[s,t]\ne g[s,t']$ for all pairwise distinct $s,t,t'\in S$. If $\Delta=0$ in $\F_q[T]$, then
\[
g[a_1,b_2]=g[a_2,b_1],\qquad g[a_2,b_3]=g[a_3,b_2],\qquad g[a_3,b_1]=g[a_1,b_3].
\]
\end{lemma}

\begin{proof}
Since $\Delta_0=0$ we have $e=o\ne0$, and the two products in \eqref{eq:Delta} are equal. Passing to the reciprocal polynomials we obtain $\prod_{\cL}(T+g[s,t])=\prod_{\cR}(T+g[s,t])$, so that the multisets $\{g[s,t]:(s,t)\in\cL\}$ and $\{g[s,t]:(s,t)\in\cR\}$ coincide. By assumption $g[a_1,b_2]$ is different from $g[a_1,b_3]$ and from $g[a_3,b_2]$, hence $g[a_1,b_2]=g[a_2,b_1]$. The other two equalities follow in the same way.
\end{proof}

We conclude this subsection with an auxiliary result, which will be needed for our constructions of $\MDS(3)$ codes.

\begin{lemma}\label{lem:cubic}
Let $\theta\in\F_{q^3}\setminus\F_q$ and let $D=D_0+D_1T+D_2T^2+D_3T^3\in\F_q[T]$ be such that $D(\theta)=0$. Then $D=D_3f$, where $f$ is the minimal polynomial of $\theta$ over $\F_q$. In particular
\[
D_0=-\N(\theta)\,D_3\qquad\text{and}\qquad D_1=-\Tr(\theta^{-1})\,D_0 .
\]
\end{lemma}

\begin{proof}
The polynomial $D-D_3f$ has degree at most $2$ and vanishes at $\theta$, hence it is zero. Write $f=T^3+f_2T^2+f_1T+f_0$. The roots of $f$ are $\theta,\theta^q,\theta^{q^2}$, so that $f_0=-\N(\theta)$ and $f_1=\theta^{1+q}+\theta^{1+q^2}+\theta^{q+q^2}=\N(\theta)\Tr(\theta^{-1})$.
\end{proof}

\subsection{The parabola}

\begin{theorem}\label{thm:parabola}
Let $q$ be odd, $\theta\in\F_{q^3}\setminus\F_q$ and $S\subseteq\F_q$. If no six distinct elements of $S$ have sum $-\Tr(\theta^{-1})$, then $\RS_3(\{y+\theta y^2:y\in S\})$ is an $\MDS(3)$ code of length $|S|$ over $\F_{q^3}$.
\end{theorem}

\begin{proof}
Let $g(y)=y^2$, so that $g[s,t]=s+t$ and the assumption of Lemma~\ref{lem:zero} holds. Let $\{a_i,b_i\}$, $i=1,2,3$, be pairwise disjoint pairs of elements of $S$ and let $\Delta$ be as above. By \eqref{eq:coeff}, $\Delta_1=\sigma\Delta_0$ with $\sigma=a_1+b_1+a_2+b_2+a_3+b_3$. Suppose that $\Delta(\theta)=0$. By Lemma~\ref{lem:cubic}, $\Delta_1=-\Tr(\theta^{-1})\Delta_0$. Since $\sigma\ne-\Tr(\theta^{-1})$, it follows that $\Delta_0=0$, and then $\Delta_3=0$ and $\Delta=0$, again by Lemma~\ref{lem:cubic}. By Lemma~\ref{lem:zero}, $a_1+b_2=a_2+b_1$ and $a_2+b_3=a_3+b_2$, that is, there is $\delta\in\F_q$ with $a_i=b_i+\delta$ for $i=1,2,3$. Therefore
\[
\Delta_0=
\det\begin{pmatrix}
1 & 2b_1+\delta & b_1^2+\delta b_1\\
1 & 2b_2+\delta & b_2^2+\delta b_2\\
1 & 2b_3+\delta & b_3^2+\delta b_3
\end{pmatrix}
=2(b_2-b_1)(b_3-b_1)(b_3-b_2)\ne 0,
\]
a contradiction.
\end{proof}

\begin{corollary}\label{cor:parabola}
\begin{enumerate}[label=\textup{(\alph*)}]
\item \textup{(\cite{BDG24,Fen26})} Let $q$ be odd and let $\theta\in\F_{q^3}\setminus\F_q$ be such that its minimal polynomial over $\F_q$ has no linear term. If no six distinct elements of $S\subseteq\F_q$ have sum zero, then $\RS_3(\{y+\theta y^2:y\in S\})$ is $\MDS(3)$.
\item Let $q=3^h$ with $h\ge 2$, let $\lambda\colon\F_q\to\F_3$ be a nonzero $\F_3$-linear map, $c\in\F_3$ and $S=\lambda^{-1}(c)$. Let $\theta\in\F_{q^3}$ be such that $\lambda(\Tr(\theta^{-1}))\ne0$. Then $\RS_3(\{y+\theta y^2:y\in S\})$ is an $\MDS(3)$ code of length $q/3$ over $\F_{q^3}$.
\end{enumerate}
\end{corollary}

\begin{proof}
 (a) The coefficient of $T$ in the minimal polynomial of $\theta$ is
$\N(\theta)\Tr(\theta^{-1})$. Since this coefficient vanishes and
$\N(\theta)\ne 0$, we have $\Tr(\theta^{-1})=0$. The claim follows
from Theorem~\ref{thm:parabola}. \\
(b) We have $\theta\notin\F_q$, since otherwise $\Tr(\theta^{-1})=3\theta^{-1}=0$. If $\sigma$ is the sum of six elements of $S$, then $\lambda(\sigma)=6c=0$, hence $\sigma\ne-\Tr(\theta^{-1})$.
\end{proof}

Elements $\theta$ as in (b) exist, because the trace is surjective: take $\theta=\beta^{-1}$ for any $\beta\in\F_{q^3}$ with $\lambda(\Tr(\beta))\ne0$.

\begin{remark}\label{rem:parabola}
(1) Sets $S$ as in (a) of size proportional to $q$ are obtained as $S=\lambda^{-1}(I)$, where $\lambda\colon\F_q\to\F_p$ is a nonzero $\F_p$-linear map and $I\subseteq\F_p$ is a set such that no sum of six elements of $I$ vanishes \cite{Fen26}; this requires $p\ge5$. In characteristic $3$ a set $S\subseteq\F_q$ in which no six distinct elements have sum zero has $o(q)$ elements. Indeed, by the bound of Ellenberg and Gijswijt \cite{EG17}, a subset of $\F_q$ of size proportional to $q$ contains two disjoint triples with sum zero; this was observed in \cite{Fen26}. Corollary~\ref{cor:parabola}(b) shows that the restriction disappears for other values of $\Tr(\theta^{-1})$.

(2) For $p\ge5$ Theorem~\ref{thm:parabola} is equivalent to Corollary~\ref{cor:parabola}(a). Indeed, for $c\in\F_q$,
\[
(y+c)+\theta(y+c)^2=(c+\theta c^2)+(1+2c\theta)\bigl(y+\theta'y^2\bigr),\qquad \theta'=\frac{\theta}{1+2c\theta},
\]
so that replacing $S$ by $S+c$ amounts to replacing $\theta$ by $\theta'$, and $\Tr(\theta'^{-1})=\Tr(\theta^{-1})+6c$. In characteristic $3$ this translation has no effect.
\end{remark}

\subsection{The hyperbola}

\begin{theorem}\label{thm:hyperbola}
Let $\theta\in\F_{q^3}\setminus\F_q$ and let $S\subseteq\F_q^*$ be such that
\begin{enumerate}[label=\textup{(\roman*)}]
\item no six distinct elements of $S$ have product $\N(\theta)$, and
\item $q$ is even, or $S$ does not contain three pairs of the form $\{y,-y\}$.
\end{enumerate}
Then $\RS_3(\{y+\theta y^{-1}:y\in S\})$ is an $\MDS(3)$ code of length $|S|$ over $\F_{q^3}$.
\end{theorem}

\begin{proof}
Let $g(y)=y^{-1}$, so that $g[s,t]=-(st)^{-1}$ and the assumption of Lemma~\ref{lem:zero} holds. Let $\{a_i,b_i\}$, $i=1,2,3$, be pairwise disjoint pairs of elements of $S$, let $\Delta$ be as above and $\pi=a_1b_1a_2b_2a_3b_3$. By \eqref{eq:coeff}, $\Delta_3=-\pi^{-1}\Delta_0$. Suppose that $\Delta(\theta)=0$. By Lemma~\ref{lem:cubic}, $\Delta_0=-\N(\theta)\Delta_3=\N(\theta)\pi^{-1}\Delta_0$. Since $\pi\ne\N(\theta)$ by (i), we get $\Delta_0=0$, hence $\Delta_3=0$ and $\Delta=0$. By Lemma~\ref{lem:zero}, $a_1b_2=a_2b_1$ and $a_2b_3=a_3b_2$, that is, there is $\delta\in\F_q^*$ with $a_i=\delta b_i$ for $i=1,2,3$. Therefore
\[
0=\Delta_0
=
\det\begin{pmatrix}
1 & (1+\delta)b_1 & \delta b_1^2\\
1 & (1+\delta)b_2 & \delta b_2^2\\
1 & (1+\delta)b_3 & \delta b_3^2
\end{pmatrix}
=\delta(1+\delta)(b_2-b_1)(b_3-b_1)(b_3-b_2),
\]
so that $\delta=-1$ and $a_i=-b_i$ for $i=1,2,3$. This is impossible if $q$ is even, and it contradicts (ii) if $q$ is odd.
\end{proof}

Condition (ii) cannot be omitted: if $q$ is odd, the pairs $\{y+\theta y^{-1},\,-y-\theta y^{-1}\}$ are exchanged by the map $x\mapsto-x$, and any three of them are in involution.

\begin{corollary}\label{cor:hyperbola}
\begin{enumerate}[label=\textup{(\alph*)}]
\item Let $q\ge 7$ with $q\equiv 3\pmod 4$, let $S$ be the set of nonzero squares of $\F_q$ and let $\theta\in\F_{q^3}\setminus\F_q$ be a non-square of $\F_{q^3}$. Then $\RS_3(\{y+\theta y^{-1}:y\in S\})$ is an $\MDS(3)$ code of length $(q-1)/2$ over $\F_{q^3}$.
\item Let $q>4$ be even with $q\equiv 1\pmod 3$, let $S$ be the set of nonzero cubes of $\F_q$ and let $\theta$ be a non-cube of $\F_{q^3}$. Then $\RS_3(\{y+\theta y^{-1}:y\in S\})$ is an $\MDS(3)$ code of length $(q-1)/3$ over $\F_{q^3}$.
\end{enumerate}
\end{corollary}

\begin{proof}
Let $r=2$ in (a) and $r=3$ in (b), so that $r$ divides $q-1$. The norm maps $\F_{q^3}^*$ onto $\F_q^*$ and $r$-th powers to $r$-th powers; since the $r$-th powers have index $r$ in both groups, $\N(\theta)$ is an $r$-th power in $\F_q$ if and only if $\theta$ is an $r$-th power in $\F_{q^3}$. As the product of six elements of $S$ is an $r$-th power, (i) holds. In (a), $-1$ is not a square in $\F_q$, so that $S\cap(-S)=\emptyset$ and (ii) holds. In (b) we have $\theta\notin\F_q$, because every $a\in\F_q^*$ satisfies $a^{(q^3-1)/3}=(a^{q-1})^{(q^2+q+1)/3}=1$ and is therefore a cube in $\F_{q^3}$.
\end{proof}

In both cases one can take for $\theta$ a primitive element of $\F_{q^3}$.

\begin{remark}\label{rem:degree4}
The proofs of Theorems~\ref{thm:parabola} and~\ref{thm:hyperbola} show that the polynomial $\Delta$ is not zero, except when $g(y)=y^{-1}$, $q$ is odd and $a_i=-b_i$ for $i=1,2,3$. Since $\Delta$ has degree at most $3$, it does not vanish at elements of degree at least $4$ over $\F_q$. Hence, if $\theta$ has degree $4$ over $\F_q$, then $\RS_3(\{y+\theta y^2:y\in\F_q\})$ is $\MDS(3)$ for $q$ odd, which is \cite[Theorem~36]{BDG24}, and $\RS_3(\{y+\theta y^{-1}:y\in\F_q^*\})$ is $\MDS(3)$ for $q$ even.
\end{remark}

\subsection{The ellipse}

Let $M=Z^2-\tau Z+\mu\in\F_q[Z]$ be an irreducible polynomial, with roots $\omega$ and $\bar\omega=\omega^q$ in $\F_{q^2}$, and let $U$ be the group of $(q+1)$-th roots of unity of $\F_{q^2}$. For $y\in\F_q$ put
\[
u(y)=\frac{y-\omega}{y-\bar\omega}.
\]
Then $u(y)^q=u(y)^{-1}$, and $u$ is a bijection from $\F_q$ onto $U\setminus\{1\}$. For $\theta\in\F_{q^3}\setminus\F_q$ with minimal polynomial $f$ over $\F_q$ put
\[
\nu(\theta)=\frac{f(-\omega)}{f(-\bar\omega)}\in U .
\]

\begin{theorem}\label{thm:ellipse}
Let $\theta\in\F_{q^3}\setminus\F_q$ and let $S\subseteq\F_q$ be such that
\begin{enumerate}[label=\textup{(\roman*)}]
\item there are no six distinct elements $y_1,\dots,y_6$ of $S$ with $u(y_1)\cdots u(y_6)=\nu(\theta)$, and
\item $q$ is even, or $S$ does not contain three pairs $\{y,y'\}$ with $u(y')=-u(y)$.
\end{enumerate}
Then $\RS_3(\{(y+\theta)/M(y):y\in S\})$ is an $\MDS(3)$ code of length $|S|$ over $\F_{q^3}$.
\end{theorem}

\begin{proof}
Put $\theta'=(\theta+\omega)/(\theta+\bar\omega)\in\F_{q^6}$. Since $\tau=\omega+\bar\omega$ and $M(y)=(y-\omega)(y-\bar\omega)$, a direct computation gives, for $y\in\F_q$ and $u=u(y)$,
\begin{equation}\label{eq:ellipse}
(\omega-\bar\omega)^2\,\frac{y+\theta}{M(y)}=(\theta+\bar\omega)\bigl(u+\theta'u^{-1}\bigr)-(2\theta+\tau).
\end{equation}
Hence the set $X=\{(y+\theta)/M(y):y\in S\}$ is the image of $X'=\{u+\theta'u^{-1}:u\in u(S)\}$ under a map $x\mapsto cx+d$ with $c\in\F_{q^6}^*$ and $d\in\F_{q^6}$, and by the remarks after Lemma~\ref{lem:RS} it suffices to show that $\RS_3(X')$ is $\MDS(3)$. We apply Theorem~\ref{thm:hyperbola} to the field $\F_{q^2}$, the set $u(S)\subseteq\F_{q^2}^*$ and the element $\theta'$. First, $\theta'\notin\F_{q^2}$, since otherwise $\theta\in\F_{q^2}\cap\F_{q^3}=\F_q$. Next, the conjugates of $\theta$ over $\F_{q^2}$ are the roots of $f$, so that the norm of $\theta+\omega$ with respect to $\F_{q^6}/\F_{q^2}$ is $-f(-\omega)$, and the norm of $\theta'$ is $\nu(\theta)$. Therefore conditions (i) and (ii) of Theorem~\ref{thm:hyperbola} for $u(S)$ and $\theta'$ are the conditions (i) and (ii) above.
\end{proof}

\begin{corollary}\label{cor:ellipse}
Let $r=2$ if $q\equiv1\pmod4$, and $r=3$ if $q>2$ is even and $q\equiv2\pmod3$. Let $H$ be the subgroup of index $r$ of $U$, let $\zeta\in U\setminus H$ and
\[
S=\{y\in\F_q: u(y)\in\zeta H\}.
\]
Let $\theta\in\F_{q^3}\setminus\F_q$ be such that $\nu(\theta)\notin H$. Then $\RS_3(\{(y+\theta)/M(y):y\in S\})$ is an $\MDS(3)$ code of length $(q+1)/r$ over $\F_{q^3}$. Moreover, if $\xi$ is a generator of the group $V$ of $(q^3+1)$-th roots of unity of $\F_{q^6}$, then
\[
\theta=\frac{\omega-\bar\omega\,\xi}{\xi-1}
\]
is an element of $\F_{q^3}\setminus\F_q$ with $\nu(\theta)\notin H$.
\end{corollary}

\begin{proof}
In both cases $r$ divides $q+1$. Since $1\notin\zeta H$, we have $|S|=|H|=(q+1)/r$. As $r$ divides $6$, the product of six elements of $\zeta H$ lies in $H$, and (i) of Theorem~\ref{thm:ellipse} holds. If $q\equiv1\pmod4$, then $|H|=(q+1)/2$ is odd, so that $-1\notin H$, and $u$ and $-u$ lie in different cosets of $H$; this gives (ii).

For the last assertion, let $\theta\in\F_{q^3}$ and $\theta'=(\theta+\omega)/(\theta+\bar\omega)$, so that $\theta=(\omega-\bar\omega\theta')/(\theta'-1)$. Since $\omega^{q^3}=\bar\omega$, we have $\theta'^{q^3}=\theta'^{-1}$, and $\theta\mapsto\theta'$ is a bijection from $\F_{q^3}$ onto $V\setminus\{1\}$; moreover, if $\theta\in\F_q$, then $\theta'^q=\theta'^{-1}$, that is, $\theta'\in U$. For $z\in V$ we have $z^{q^4}=z^{-q}$, so that the norm of $z$ with respect to $\F_{q^6}/\F_{q^2}$ is $z^{1+q^2+q^4}=z^{q^2-q+1}$. Now let $\xi$ be a generator of $V$ and let $\theta$ be the element of $\F_{q^3}$ with $\theta'=\xi$. Then $\theta\notin\F_q$, because $\xi\notin U$. The norm $\xi^{q^2-q+1}$ of $\xi$ is a generator of the group $U$ of order $q+1$, hence it does not lie in the proper subgroup $H$, and it is equal to $\nu(\theta)$, as shown in the proof of Theorem~\ref{thm:ellipse}.
\end{proof}

\subsection{The point at infinity}

\begin{proposition}\label{prop:infinity}
Let $S\subseteq\F_q$ and $g\colon S\to\F_q$ be such that $g[s,t]\ne g[s,t']$ for all pairwise distinct $s,t,t'\in S$. Let $\theta$ be an element of degree at least $3$ over $\F_q$ and $X=\{y+\theta g(y):y\in S\}$. If $\RS_3(X)$ is $\MDS(3)$, then $\RS_3(X\cup\{\infty\})$ is $\MDS(3)$.
\end{proposition}

\begin{proof}
For $y\in S$ put $x_y=y+\theta g(y)$. By Lemma~\ref{lem:RS} we have to show that the pairs $\{x_{a_1},x_{b_1}\}$, $\{x_{a_2},x_{b_2}\}$ and $\{x_{a_3},\infty\}$ are not in involution when $a_1,b_1,a_2,b_2,a_3$ are distinct elements of $S$. The corresponding determinant is
\[
\det\begin{pmatrix}1&x_{a_1}+x_{b_1}&x_{a_1}x_{b_1}\\1&x_{a_2}+x_{b_2}&x_{a_2}x_{b_2}\\0&1&x_{a_3}\end{pmatrix}
=(x_{a_1}-x_{a_3})(x_{b_1}-x_{a_3})-(x_{a_2}-x_{a_3})(x_{b_2}-x_{a_3}),
\]
and by \eqref{eq:diff} it is the value at $\theta$ of the polynomial
\[
e\,\bigl(1+T\,g[a_1,a_3]\bigr)\bigl(1+T\,g[b_1,a_3]\bigr)-o\,\bigl(1+T\,g[a_2,a_3]\bigr)\bigl(1+T\,g[b_2,a_3]\bigr),
\]
where $e=(a_1-a_3)(b_1-a_3)$ and $o=(a_2-a_3)(b_2-a_3)$ are nonzero elements of $\F_q$. This polynomial has degree at most $2$, so it vanishes at $\theta$ only if it is zero. In that case $e=o$ and, as in the proof of Lemma~\ref{lem:zero}, the multisets $\{g[a_1,a_3],g[b_1,a_3]\}$ and $\{g[a_2,a_3],g[b_2,a_3]\}$ coincide. By the assumption on $g$, the element $a_1$ then coincides with $a_2$ or with $b_2$, a contradiction.
\end{proof}

\begin{corollary}\label{cor:infinity}
Let $X$ be the set of evaluation points of one of the codes of Theorems~\ref{thm:parabola}, \ref{thm:hyperbola} and~\ref{thm:ellipse}, of Corollaries~\ref{cor:parabola}, \ref{cor:hyperbola} and~\ref{cor:ellipse}, or of Remark~\ref{rem:degree4}. Then $\RS_3(X\cup\{\infty\})$ is an $\MDS(3)$ code of length $|X|+1$.
\end{corollary}

\begin{proof}
For $g(y)=y^2$ and $g(y)=y^{-1}$ we have $g[s,t]=s+t$ and $g[s,t]=-(st)^{-1}$, so that Proposition~\ref{prop:infinity} applies. In Theorem~\ref{thm:ellipse} the set $X$ is the image of $X'=\{u+\theta'u^{-1}:u\in u(S)\}$ under a map $x\mapsto cx+d$, and $\theta'$ has degree $3$ over $\F_{q^2}$. By Proposition~\ref{prop:infinity}, applied to the field $\F_{q^2}$, the code $\RS_3(X'\cup\{\infty\})$ is $\MDS(3)$, and so is $\RS_3(X\cup\{\infty\})$ by the remarks after Lemma~\ref{lem:RS}.
\end{proof}

\subsection{Proof of Theorem~\ref{thm:main} and Corollary~\ref{cor:main}}

If $q\equiv3\pmod4$, take the evaluation set given by Corollary~\ref{cor:hyperbola}(a); if $q\equiv1\pmod4$, that of Corollary~\ref{cor:ellipse} with $r=2$; if $q$ is a power of $4$, that of Corollary~\ref{cor:hyperbola}(b); and if $q$ is an odd power of $2$, that of Corollary~\ref{cor:ellipse} with $r=3$. In the first and in the third case $\theta$ can be any primitive element of $\F_{q^3}$. In the other two cases $M$ is any irreducible quadratic polynomial over $\F_q$, and $\theta$ is given by Corollary~\ref{cor:ellipse} in terms of a generator of the group of $(q^3+1)$-th roots of unity of $\F_{q^6}$. By Corollary~\ref{cor:infinity} the point at infinity can be added to the evaluation points. This proves Theorem~\ref{thm:main}.

For Corollary~\ref{cor:main}, let $q$ be as in its statement. Then $q\ge5$ and $n_q+1\ge n$. Let $X$ be the set of Theorem~\ref{thm:main}, let $a\in\F_{q^3}\setminus X$, and let $X'$ be the image of $X\cup\{\infty\}$ under the map $x\mapsto(x-a)^{-1}$, which sends $\infty$ to $0$. Then $X'\subseteq\F_{q^3}$, $|X'|=n_q+1$, and $\RS_3(X')$ is $\MDS(3)$ by the remarks after Lemma~\ref{lem:RS}. By Lemma~\ref{lem:RS}, $\RS_3(X'')$ is $\MDS(3)$ for every $X''\subseteq X'$ with $|X''|=n$. Finally, by the minimality of $q$ we have $q/p<2n-1$, respectively $q/p<3n-2$. \qed

\medskip

Table~\ref{tab:lengths} compares the lengths of the known explicit $\MDS(3)$ Reed--Solomon codes of dimension three over $\F_{q^3}$.

\begin{table}[ht]
\centering
\renewcommand{\arraystretch}{1.2}
\begin{tabular}{lll}
\toprule
$q$ & \cite{BDG24,Fen26} & this paper\\
\midrule
$2^h$ & -- & $(q-1)/3$ for $h$ even, $(q+1)/3$ for $h$ odd\\
$3^h$ & -- & $(q\pm1)/2$; $q/3$ with the points $y+\theta y^2$\\
$5^h$ & $q/5$ & $(q+1)/2$\\
$7^h$ & $q/7$ & $(q\pm1)/2$\\
$p^h$, $p\ge11$ & $\lfloor(p-1)/6\rfloor\,q/p$ & $(q\pm1)/2$\\
\bottomrule
\end{tabular}
\caption{Lengths of explicit $\MDS(3)$ Reed--Solomon codes of dimension three over $\F_{q^3}$. The sign is $-$ if $q\equiv3\pmod4$ and $+$ if $q\equiv1\pmod 4$. By Corollary~\ref{cor:infinity} each of these codes can be extended by one coordinate.}
\label{tab:lengths}
\end{table}

\section{Bounds and remarks}\label{sec:remarks}

\subsection{A lower bound for Reed--Solomon codes}

The bound of Proposition~\ref{prop:lower} can be improved for the codes whose arc is contained in a conic, that is, for the codes $\RS_3(X)$ with $X\subseteq\F_q\cup\{\infty\}$.

Let $G$ be a finite abelian group, written multiplicatively. A subset $S$ of $G$ is a \emph{Sidon set} if $xy=zw$ with $x,y,z,w\in S$ implies $\{x,y\}=\{z,w\}$, and it is a \emph{weak Sidon set} if this holds whenever $x\ne y$ and $z\ne w$, that is, if the products of two distinct elements of $S$ are pairwise distinct; see \cite{Ruz93}. If $S$ is a Sidon set with $m$ elements, then the quotients $xy^{-1}$ with $x\ne y$ in $S$ are pairwise distinct, hence $m(m-1)\le|G|-1$. For a weak Sidon set the quotients need not be distinct, and counting the products only gives $\binom m2\le|G|$. Haanp\"a\"a, Huima and \"Osterg{\aa}rd showed that a weak Sidon set in a cyclic group satisfies almost the same inequality as a Sidon set. For weak Sidon sets of integers contained in $\{1,\dots,N\}$ the corresponding bound $m\le N^{1/2}+4N^{1/4}+11$ is due to Ruzsa \cite{Ruz93}.

\begin{lemma}[{\cite[Theorem~3]{HHO04}}]\label{lem:sidon}
Let $G$ be a cyclic group of order $N$ and let $S\subseteq G$ be a weak Sidon set with $m$ elements. Then $m(m-3)\le N$.
\end{lemma}

The bound is attained for $N=28$ and $N=40$ \cite[Table~1]{HHO04}.

\begin{theorem}\label{thm:conic}
Let $X\subseteq\F_q\cup\{\infty\}$ with $|X|=n\ge3$. If $\RS_3(X)$ is $\MDS(3)$, then $q\ge n^2-7n+11$.
\end{theorem}

\begin{proof}
The group $\mathrm{PGL}(2,q)$ is transitive on the pairs of elements of $\F_q\cup\{\infty\}$, so by the remarks after Lemma~\ref{lem:RS} we may assume that $0,\infty\in X$. Let $S=X\setminus\{0,\infty\}\subseteq\F_q^*$, and let $\{x,y\}\ne\{z,w\}$ be two pairs of distinct elements of $S$ such that $xy=zw$. These pairs are disjoint. The polynomial associated with the pair $\{0,\infty\}$ is $Z$, and
\[
(Z-x)(Z-y)-(Z-z)(Z-w)=(z+w-x-y)Z ,
\]
so that the pairs $\{x,y\}$, $\{z,w\}$ and $\{0,\infty\}$ are in involution, which contradicts Lemma~\ref{lem:RS}. Hence $S$ is a weak Sidon set in the cyclic group $\F_q^*$, and Lemma~\ref{lem:sidon}, applied to $m=n-2$, gives $(n-2)(n-5)\le q-1$.
\end{proof}

For $n\ge8$ this bound is larger than that of Proposition~\ref{prop:lower}, and asymptotically it is twice as large. In particular, an $\MDS(3)$ Reed--Solomon code of dimension three and length $n$ requires a field with at least $(1-o(1))n^2$ elements. Geometrically, the chords of a conic which meet a fixed chord $\ell$ in a given point are the pairs with a given product in a suitable parametrization of the conic by $\F_q^*$, and the proof shows that at most about half of the points of $\ell$ lie on a second secant of the arc; the argument of Proposition~\ref{prop:lower} only uses that there are at most $q-1$ such points.

In the terminology of \cite{NW26}, Theorem~\ref{thm:conic} says that a projective $2$-Sidon set $A\subseteq\F_q$ satisfies $|A|^2-7|A|+11\le q$, and therefore $|A|<\sqrt q+4$. This is an upper bound for the quantity considered in \cite[Problem~6.4]{NW26} for $h=2$. For arbitrary point sets in general position on level two, the counting argument of \cite[Theorem~6.3]{NW26} gives $\mathrm{gen}_2(q)\le(8^{1/4}+o(1))\,q^{1/2}$, and Proposition~\ref{prop:lower} gives $\mathrm{gen}_2(q)\le(\sqrt2+o(1))\,q^{1/2}$.

\subsection{Subsets of a plane}

Let $\theta\in\F_{q^3}\setminus\F_q$. The sets of evaluation points of Section~\ref{sec:constructions} are contained in the two-dimensional $\F_q$-subspace $\F_q+\theta\F_q$ of $\F_{q^3}$. In the coordinates $(a,b)\mapsto a+\theta b$ this is the affine plane $\AG(2,q)$, and the points $y+\theta y^2$, $y+\theta y^{-1}$ and $(y+\theta)/M(y)$ are the points of the conics
\[
b=a^2,\qquad ab=1,\qquad a^2-\tau ab+\mu b^2=b,
\]
which have one, two and no points on the line at infinity, respectively. Their affine points are parametrized by the groups $(\F_q,+)$, $\F_q^*$ and $U$, the origin of the third conic corresponding to $u=1$. In these terms, Theorems~\ref{thm:parabola}, \ref{thm:hyperbola} and~\ref{thm:ellipse} say that if three pairwise disjoint pairs of points of the conic are in involution as elements of $\F_{q^3}$, then either the six parameters have a prescribed sum, respectively product, depending on $\theta$, or the two parameters of each pair differ by the element of order two of the group; the second case does not occur for the parabola.

The following bounds show that a subset of $\F_q+\theta\F_q$ defining an $\MDS(3)$ code cannot be much larger than the sets of Theorem~\ref{thm:main}.

\begin{proposition}\label{prop:plane}
Let $\F$ be a field containing $\F_q$, let $V\subseteq\F$ be an $\F_q$-subspace of dimension $d$ and let $X\subseteq V$ be such that $\RS_3(X)$ is $\MDS(3)$.
\begin{enumerate}[label=\textup{(\alph*)}]
\item $\binom{|X|}2\le2q^d$. In particular $|X|\le2q$ if $d=2$.
\item If $q$ is odd, then $|X|<\sqrt{3q^d}+2$. In particular $|X|<\sqrt3\,q+2$ if $d=2$.
\end{enumerate}
\end{proposition}

\begin{proof}
Let $\{u_i,v_i\}$, $i=1,2,3$, be distinct pairs of elements of $X$ with the same sum $w$. They are pairwise disjoint, and the polynomials $(Z-u_i)(Z-v_i)=Z^2-wZ+u_iv_i$ are linearly dependent; hence the three pairs are in involution. By Lemma~\ref{lem:RS}, every element of $V$ is therefore the sum of at most two pairs of elements of $X$. This gives (a).

Let $q$ be odd and $n=|X|$. For $w\in V$ let $r(w)$ be the number of $(x,y)\in X^2$ with $x+y=w$. Then $r(w)=2\rho(w)+\varepsilon(w)$, where $\rho(w)\le2$ is the number of pairs $\{x,y\}\subseteq X$, $x\ne y$, with sum $w$, and $\varepsilon(w)=1$ if $w/2\in X$ and $\varepsilon(w)=0$ otherwise. Since $\sum_w\rho(w)=\binom n2$ and $\sum_w\varepsilon(w)=n$,
\[
\sum_{w\in V}r(w)^2=\sum_{w\in V}\bigl(4\rho(w)^2+4\rho(w)\varepsilon(w)+\varepsilon(w)\bigr)\le8\binom n2+8n+n=4n^2+5n .
\]
On the other hand, $\sum_wr(w)^2$ is the number of $(x,y,x',y')\in X^4$ with $x-x'=y'-y$, that is, $\sum_{t\in V}\delta(t)^2$, where $\delta(t)$ is the number of $(x,x')\in X^2$ with $x-x'=t$. We have $\delta(0)=n$ and $\sum_{t\ne0}\delta(t)=n^2-n$, hence $\sum_t\delta(t)^2\ge n^2+(n^2-n)^2/(q^d-1)$ by the Cauchy--Schwarz inequality. Therefore $n(n-1)^2\le(3n+5)(q^d-1)<3(n+2)q^d$. Since $n(n-1)^2-(n+2)(n-2)^2=5n-8>0$, we obtain $(n-2)^2<3q^d$.
\end{proof}

For $q$ even the second argument gives $n(n-1)\le4(q^d-1)$, which is essentially (a). For the two conics with a centre of symmetry there is a sharper bound.

\begin{proposition}\label{prop:centre}
Let $\F$ be a field of odd characteristic, let $Y\subseteq\F$ be a finite set such that $w-Y=Y$ for some $w\in\F$ with $w/2\notin Y$, and let $X\subseteq Y$. If $\RS_3(X)$ is $\MDS(3)$, then $|X|\le|Y|/2+2$.
\end{proposition}

\begin{proof}
The set $Y$ is the union of $|Y|/2$ pairs $\{y,w-y\}$, which have the same sum. As in the proof of Proposition~\ref{prop:plane}, at most two of these pairs are contained in $X$.
\end{proof}

Let $q$ be odd and $\theta\in\F_{q^3}\setminus\F_q$. The hyperbola $Y=\{y+\theta y^{-1}:y\in\F_q^*\}$ satisfies $Y=-Y$ and has $q-1$ elements. The ellipse $Y=\{(y+\theta)/M(y):y\in\F_q\}\cup\{0\}$ has $q+1$ elements; by \eqref{eq:ellipse} they correspond to the elements $u+\theta'u^{-1}$, $u\in U$, the element $0$ corresponding to $u=1$, and the map $u\mapsto-u$ shows that $Y=w-Y$ with $w=-2(2\theta+\tau)/(\omega-\bar\omega)^2$. In both cases $w/2\notin Y$, because $y^2\ne-\theta$ for $y\in\F_q$ and $u^2\ne-\theta'$ for $u\in U$. By Proposition~\ref{prop:centre}, a subset $X$ of the hyperbola or of the ellipse such that $\RS_3(X)$ is $\MDS(3)$ has at most $(q+3)/2$, respectively $(q+5)/2$, elements, whatever $\theta$ is. Hence the sets of Corollary~\ref{cor:hyperbola}(a) and of Corollary~\ref{cor:ellipse} with $r=2$ have the largest possible size up to two elements. For the parabola with $q$ odd, and for the hyperbola and the ellipse with $q$ even, there is no bound of this kind, and we do not know how large the set $S$ can be.

\subsection{An open problem}

For $[n,3]$ $\MDS(3)$ codes the smallest field size lies between $\binom{n-2}2+1$ and $(8+o(1))n^3$, and for Reed--Solomon codes it lies between $n^2-7n+11$ and $(8+o(1))n^3$. It is not known whether the order $n^2$ can be attained \cite[Question~18]{BDG24}. By Proposition~\ref{prop:plane}, an improvement of the exponent $3$ cannot be obtained from Reed--Solomon codes over $\F_{q^3}$ whose evaluation points lie in a two-dimensional $\F_q$-subspace. In the terminology of \cite{NW26}, the largest size of a projective $2$-Sidon set in $\F_q$ is at most $(1+o(1))q^{1/2}$ and, when $q$ is a cube, at least of order $q^{1/3}$. Its order of magnitude is not known; see \cite[Problem~6.4]{NW26}.

\section*{Acknowledgments}
This research has been partially supported by the Italian National Group for Algebraic and Geometric Structures and their Applications (GNSAGA -- INdAM). A. Neri is supported by the University of Naples Federico II through the FRA2024 Project CUP E63C26001530001  ``NHACT -- New Horizons in Algebraic Coding Theory''.

\section*{Declaration on the use of AI tools}
The authors used Claude (Anthropic) to improve the exposition, check mathematical arguments, and assist in the proofs based on ideas provided by the authors. All results and proofs were independently verified by the authors, who assume full responsibility for the content of the manuscript.

\bibliographystyle{abbrv}
\bibliography{mds3_paper}

\end{document}